\documentclass[11pt]{article}
\usepackage[margin=1.15in]{geometry}
\usepackage{amsmath,amssymb,amsthm}
\usepackage[noend]{algpseudocode}
\usepackage[colorlinks=true,linkcolor=blue,citecolor=blue,urlcolor=blue]{hyperref}
\hypersetup{pdftitle={Parity counts for exact bit-by-bit PDC sampling of contingency tables},
  pdfauthor={Stephen DeSalvo}}
\DeclareTextSymbolDefault{\textsection}{OMS}
\DeclareTextSymbolDefault{\textasteriskcentered}{OMS}

\newtheorem{theorem}{Theorem}
\newtheorem{lemma}[theorem]{Lemma}
\newtheorem{proposition}[theorem]{Proposition}
\newtheorem{corollary}[theorem]{Corollary}

\theoremstyle{definition}
\newtheorem{definition}[theorem]{Definition}

\makeatletter
\newcounter{namedalg}
\newenvironment{namedalgorithm}[2]{\par\addvspace{\topsep}\noindent
  \refstepcounter{namedalg}\protected@edef\@currentlabel{#1}%
  \textbf{Algorithm #1} (#2)\textbf{.}\enskip\ignorespaces}{\par\addvspace{\topsep}}

\makeatother

\theoremstyle{remark}
\newtheorem{remark}[theorem]{Remark}
\newtheorem*{remark*}{Remark}
\newtheorem{example}[theorem]{Example}

\newcommand{\dtv}{d_{\mathrm{TV}}}

\newcommand{\PP}{\mathbb{P}}

\newcommand{\N}{\mathbb{N}}

\newcommand{\br}{\boldsymbol{r}}
\newcommand{\bc}{\boldsymbol{c}}

\newcommand{\T}{\mathcal{T}}

\title{Parity counts for exact bit-by-bit\\ PDC sampling of contingency tables}
\author{Stephen DeSalvo\thanks{Independent researcher. Email:
\texttt{stephendesalvo@gmail.com}.}}
\date{November 30, 2026}

\newif\ifarxiv\arxivtrue
\begin{document}
\maketitle

\begin{abstract}
DeSalvo and Zhao sample a uniform $m\times n$ contingency table with
margins $(\br,\bc)$ one binary digit at a time, and decide each bit from
numbers of tables with prescribed entry parities.  We give a recurrence
over the binary layers of a table that computes these numbers exactly.
It has at most $n^{m}m^{n-1}$ arguments at each of its
$1+\lfloor\log_2M\rfloor$ depths, $M$ the largest margin, and each
argument has at most $(\lfloor n/2\rfloor+1)^{m}(\lfloor m/2\rfloor+1)^{n-1}$
terms.  With it the sampler returns $S$ exactly uniform tables in
$O\bigl(mn2^{mn}+(\tbinom{n+2}{2}^{m}\tbinom{m+2}{2}^{n-1}+S\,mn(n/2+1)^{m}(m/2+1)^{n-1})\log M\bigr)$
operations on integers of $O(mn\log M)$ bits, and uses at most
$\log_2|\T(\br,\bc)|+3$ random bits per table in expectation.
\end{abstract}
\begin{quotation}\small
\noindent\emph{2020 Mathematics Subject Classification.}
Primary 62H17; Secondary 60C05, 52B99.
\par\smallskip
\noindent\emph{Keywords.}
Contingency tables; exact sampling; probabilistic divide-and-conquer;
parity counts; transportation polytope.
\end{quotation}

\section{Introduction}\label{sec:intro}

Let $\T(\br,\bc)$ be the set of $m\times n$ nonnegative integer tables
with row sums $\br=(r_1,\dots,r_m)$ and column sums
$\bc=(c_1,\dots,c_n)$, $\sum_ir_i=\sum_jc_j$, and
$M=\max_{i,j}\{r_i,c_j\}$.  DeSalvo and Zhao \cite{DZ20} sample
$\T(\br,\bc)$ uniformly by probabilistic divide-and-conquer
\cite{AD16}: they draw the least significant bit of every entry,
subtract it, halve the margins, and recurse.  Their Algorithm~1
decides the bits one cell at a time, with probabilities that are
ratios of the numbers
\[
\Sigma(\br,\bc,\mathcal O)=\bigl|\{T\in\T(\br,\bc):T_{ij}\ \text{even for }(i,j)\in\mathcal O\}\bigr|,
\]
$\mathcal O$ a set of cells.  \cite{DZ20} gives no formula for these
numbers.  We give one, and with it the algorithm and its cost.

A table is $T=\varepsilon+2T'$ with $\varepsilon=T\bmod2$.  If
$\boldsymbol\rho(\varepsilon)$ and $\boldsymbol\gamma(\varepsilon)$ are the
row and column sums of $\varepsilon$, then $T'$ has margins
$\bigl((\br-\boldsymbol\rho(\varepsilon))/2,(\bc-\boldsymbol\gamma(\varepsilon))/2\bigr)$.
Grouping the layers $\varepsilon$ by their margins gives
\begin{equation}\label{eq:rec}
|\T(\mathbf a,\mathbf b)|=\sum_{(\boldsymbol\rho,\boldsymbol\gamma)\in\mathcal L(\mathbf a,\mathbf b)}
N_{01}(\boldsymbol\rho,\boldsymbol\gamma)\,
\Bigl|\T\Bigl(\frac{\mathbf a-\boldsymbol\rho}{2},\frac{\mathbf b-\boldsymbol\gamma}{2}\Bigr)\Bigr|,
\end{equation}
where $\mathcal L(\mathbf a,\mathbf b)$ is the set of pairs
$(\boldsymbol\rho,\boldsymbol\gamma)\le(\mathbf a,\mathbf b)$ with the
parities of $(\mathbf a,\mathbf b)$ and equal sums, and
$N_{01}(\boldsymbol\rho,\boldsymbol\gamma)$ is the number of $0/1$
matrices with margins $(\boldsymbol\rho,\boldsymbol\gamma)$.  After
$\ell$ halvings a row sum lies in an interval of length less than $n$
and a column sum in one of length less than $m$.  So \eqref{eq:rec}
has at most $n^{m}m^{n-1}$ arguments at each of its
$1+\lfloor\log_2M\rfloor$ depths.

An operation is an addition, a comparison, or a multiplication by an
integer of at most $mn$ bits, on integers of at most
$mn\log_2(2M+2)$ bits.  Forming the residual argument of a term and
locating its stored value take $O(m+n)$ further steps on integers of
$O(\log(mnM))$ bits; their bit cost is below that of the term's
multiplication, and they are not counted.

\begin{theorem}\label{thm:main}
For all $m,n\ge2$, margins $(\br,\bc)$ with $M\ge2$, and sets
$\mathcal O$ of cells:
\begin{enumerate}
\item[(i)] $\Sigma(\br,\bc,\mathcal O)$ is computed exactly in
$O\bigl(mn2^{mn}+\tbinom{n+2}{2}^{m}\tbinom{m+2}{2}^{n-1}\log M\bigr)$
operations;
\item[(ii)] Algorithm~1 of \cite{DZ20} with these counts returns $S$
exactly uniform elements of $\T(\br,\bc)$ in
\[
O\Bigl(mn2^{mn}+\Bigl(\tbinom{n+2}{2}^{m}\tbinom{m+2}{2}^{n-1}+S\,mn(\tfrac n2+1)^{m}(\tfrac m2+1)^{n-1}\Bigr)\log M\Bigr)
\]
operations, and, with every bit decided from one uniform by interval
refinement as in Proposition~\ref{prop:bits}, uses at most
$\log_2|\T(\br,\bc)|+3$ random bits per table in expectation.
\end{enumerate}
\end{theorem}

Section~\ref{sec:recursion} gives the recurrence and the counts.
Section~\ref{sec:sampler} gives the sampler, the proof of
Theorem~\ref{thm:main}, and a version that keeps only leading bits.
Section~\ref{sec:tworows} treats two rows, and
Section~\ref{sec:computations} reports computations.  Each result is
checked in exact arithmetic by a self-contained script in the ancillary
directory \texttt{verify/}, named after the result.

\section{The layer recursion}\label{sec:recursion}

For $\boldsymbol\rho\in\N^{m}$ and $\boldsymbol\gamma\in\N^{n}$ let
\begin{equation}\label{eq:n01}
N_{01}(\boldsymbol\rho,\boldsymbol\gamma)
=[x^{\boldsymbol\rho}y^{\boldsymbol\gamma}]\prod_{i=1}^{m}\prod_{j=1}^{n}(1+x_iy_j),
\end{equation}
the number of $m\times n$ matrices with entries in $\{0,1\}$, row sums
$\boldsymbol\rho$ and column sums $\boldsymbol\gamma$.  It depends on
$\boldsymbol\rho$ and $\boldsymbol\gamma$ only; the margins
$(\mathbf a,\mathbf b)$ of a table enter only through the set
$\mathcal L(\mathbf a,\mathbf b)$ of Definition~\ref{def:layerdp}, and
one table of $N_{01}$ serves every argument of the recursion.

\begin{definition}[The layer recursion]\label{def:layerdp}
For $\ell\ge0$ let
\[
\begin{aligned}
\mathcal A_\ell=\Bigl\{(\mathbf a,\mathbf b)\in\N^{m}\times\N^{n}:\ &
\Bigl\lceil\frac{r_i-n(2^{\ell}-1)}{2^{\ell}}\Bigr\rceil\vee0\le a_i\le
\Bigl\lfloor\frac{r_i}{2^{\ell}}\Bigr\rfloor\ \ \forall i,\\
&\Bigl\lceil\frac{c_j-m(2^{\ell}-1)}{2^{\ell}}\Bigr\rceil\vee0\le b_j\le
\Bigl\lfloor\frac{c_j}{2^{\ell}}\Bigr\rfloor\ \ \forall j,\ \
\textstyle\sum_ia_i=\sum_jb_j\Bigr\},
\end{aligned}
\]
so that $\mathcal A_0=\{(\br,\bc)\}$ and
$\mathcal A_\ell=\{(\mathbf 0,\mathbf 0)\}$ for $\ell>\log_2M$.  For
$(\mathbf a,\mathbf b)\in\mathcal A_\ell$ let
\[
\begin{aligned}
\mathcal L(\mathbf a,\mathbf b)=\Bigl\{(\boldsymbol\rho,\boldsymbol\gamma):\ &
0\le\rho_i\le\min(a_i,n),\ \rho_i\equiv a_i\ (\mathrm{mod}\ 2)\ \ \forall i,\\
&0\le\gamma_j\le\min(b_j,m),\ \gamma_j\equiv b_j\ (\mathrm{mod}\ 2)\ \ \forall j,\ \
\textstyle\sum_i\rho_i=\sum_j\gamma_j\Bigr\},
\end{aligned}
\]
$K'_\ell=\max_{(\mathbf a,\mathbf b)\in\mathcal A_\ell}|\mathcal L(\mathbf a,\mathbf b)|$,
$\lambda(\br,\bc)=\sum_{\ell=0}^{\lfloor\log_2M\rfloor}|\mathcal A_\ell|K'_\ell$,
and define $C_\ell:\mathcal A_\ell\to\N$ by
\begin{equation}\label{eq:layercount}
\begin{gathered}
C_{1+\lfloor\log_2M\rfloor}(\mathbf 0,\mathbf 0)=1,\\
C_\ell(\mathbf a,\mathbf b)
=\sum_{(\boldsymbol\rho,\boldsymbol\gamma)\in\mathcal L(\mathbf a,\mathbf b)}
N_{01}(\boldsymbol\rho,\boldsymbol\gamma)\,
C_{\ell+1}\Bigl(\frac{\mathbf a-\boldsymbol\rho}{2},
\frac{\mathbf b-\boldsymbol\gamma}{2}\Bigr)
\quad(\ell=\lfloor\log_2M\rfloor,\dots,0).
\end{gathered}
\end{equation}
\end{definition}

\begin{lemma}[The residual stays in the next box]\label{lem:box}
For $0\le\ell\le\lfloor\log_2M\rfloor$, $(\mathbf a,\mathbf b)\in\mathcal A_\ell$
and $(\boldsymbol\rho,\boldsymbol\gamma)\in\mathcal L(\mathbf a,\mathbf b)$,
we have
$\bigl((\mathbf a-\boldsymbol\rho)/2,(\mathbf b-\boldsymbol\gamma)/2\bigr)\in\mathcal A_{\ell+1}$.
\end{lemma}

\begin{proof}
$a_i\ge\lceil(r_i-n(2^{\ell}-1))/2^{\ell}\rceil$ and $\rho_i\le n$ give
$(a_i-\rho_i)/2\ge(r_i-n(2^{\ell+1}-1))/2^{\ell+1}$, and
$a_i\le\lfloor r_i/2^{\ell}\rfloor$ gives $(a_i-\rho_i)/2\le r_i/2^{\ell+1}$;
$(a_i-\rho_i)/2$ is an integer because $\rho_i\equiv a_i$, and
$(a_i-\rho_i)/2\ge0$ because $\rho_i\le a_i$.  The columns
are the same with $m$ for $n$, and
$\sum_i(a_i-\rho_i)=\sum_j(b_j-\gamma_j)$.
\end{proof}

\begin{theorem}[Counting by layers]\label{thm:layercount}
For all $\ell$ and $(\mathbf a,\mathbf b)\in\mathcal A_\ell$,
$C_\ell(\mathbf a,\mathbf b)=|\T(\mathbf a,\mathbf b)|$.  Moreover
$|\mathcal A_\ell|\le n^{m}m^{n-1}$ and
$K'_\ell\le(\lfloor n/2\rfloor+1)^{m}(\lfloor m/2\rfloor+1)^{n-1}$.
\end{theorem}

\begin{proof}
$T\mapsto(T\bmod2,\lfloor T/2\rfloor)$ is a bijection from
$\T(\mathbf a,\mathbf b)$ onto the pairs $(\varepsilon,Y)$ with
$\varepsilon\in\{0,1\}^{m\times n}$,
$(\boldsymbol\rho(\varepsilon),\boldsymbol\gamma(\varepsilon))\in\mathcal L(\mathbf a,\mathbf b)$
and $Y\in\T\bigl((\mathbf a-\boldsymbol\rho(\varepsilon))/2,(\mathbf b-\boldsymbol\gamma(\varepsilon))/2\bigr)$.
Grouping the $\varepsilon$ by their margins gives \eqref{eq:rec}, and
$C_\ell=|\T|$ follows by downward induction on $\ell$ with
Lemma~\ref{lem:box}.  For $(\mathbf a,\mathbf b)\in\mathcal A_\ell$,
Definition~\ref{def:layerdp} gives
\[
\frac{r_i}{2^{\ell}}-n\bigl(1-2^{-\ell}\bigr)\le a_i\le\frac{r_i}{2^{\ell}},
\qquad
\frac{c_j}{2^{\ell}}-m\bigl(1-2^{-\ell}\bigr)\le b_j\le\frac{c_j}{2^{\ell}}.
\]
A closed interval of length $L$ contains at most $\lfloor L\rfloor+1$
integers.  So $a_i$ takes at most
$\lfloor n(1-2^{-\ell})\rfloor+1\le n$ values, and $b_j$ takes at most
$\lfloor m(1-2^{-\ell})\rfloor+1\le m$ values.  Given $\mathbf a$ and
$b_1,\dots,b_{n-1}$, $b_n=\sum_ia_i-\sum_{j<n}b_j$.  Hence
$|\mathcal A_\ell|\le n^{m}m^{n-1}$.  A compatible $\rho_i$ satisfies
$0\le\rho_i\le n$ and $\rho_i\equiv a_i\pmod2$, so it takes at most
$\lfloor n/2\rfloor+1$ values.  A compatible $\gamma_j$ satisfies
$0\le\gamma_j\le m$ and $\gamma_j\equiv b_j\pmod2$, so it takes at most
$\lfloor m/2\rfloor+1$ values.  Given $\boldsymbol\rho$ and
$\gamma_1,\dots,\gamma_{n-1}$, $\gamma_n=\sum_i\rho_i-\sum_{j<n}\gamma_j$.
Hence
$K'_\ell\le(\lfloor n/2\rfloor+1)^{m}(\lfloor m/2\rfloor+1)^{n-1}$.
\end{proof}

We write $C(\mathbf a,\mathbf b)$ for $C_\ell(\mathbf a,\mathbf b)$.

\begin{proposition}[Cost of the recursion]\label{prop:layercost}
$N_{01}$ is tabulated from the $2^{mn}$ matrices in $mn2^{mn}$
additions, and $C_{\lfloor\log_2M\rfloor},\dots,C_0$ then cost at most
$\lambda(\br,\bc)$ multiplications and $\lambda(\br,\bc)$ additions,
\[
\lambda(\br,\bc)\le(1+\lfloor\log_2M\rfloor)\,n^{m}m^{n-1}
\Bigl(\Bigl\lfloor\frac n2\Bigr\rfloor+1\Bigr)^{m}
\Bigl(\Bigl\lfloor\frac m2\Bigr\rfloor+1\Bigr)^{n-1}.
\]
\end{proposition}

\begin{proof}
Each argument is evaluated once, with $|\mathcal L(\mathbf a,\mathbf b)|\le K'_\ell$
terms, each the product of $N_{01}\le2^{mn}$ and a stored value from
$\mathcal A_{\ell+1}$ (Lemma~\ref{lem:box});
$|\T(\mathbf a,\mathbf b)|\le(M+1)^{mn}$ bounds the integers, and
Theorem~\ref{thm:layercount} bounds $|\mathcal A_\ell|$ and $K'_\ell$.
\end{proof}

For a set $\mathcal O$ of cells let
\begin{equation}\label{eq:n01O}
N^{\mathcal O}_{01}(\boldsymbol\rho,\boldsymbol\gamma)
=[x^{\boldsymbol\rho}y^{\boldsymbol\gamma}]\prod_{(i,j)\notin\mathcal O}(1+x_iy_j),
\end{equation}
the number of $0/1$ matrices with margins $(\boldsymbol\rho,\boldsymbol\gamma)$
and zero entries on $\mathcal O$.

\begin{corollary}[Counts with even entries on $\mathcal O$]\label{cor:parity}
For $(\mathbf a,\mathbf b)\in\mathcal A_\ell$,
\[
\Sigma(\mathbf a,\mathbf b,\mathcal O)
=\sum_{(\boldsymbol\rho,\boldsymbol\gamma)\in\mathcal L(\mathbf a,\mathbf b)}
N^{\mathcal O}_{01}(\boldsymbol\rho,\boldsymbol\gamma)\,
C\Bigl(\frac{\mathbf a-\boldsymbol\rho}{2},\frac{\mathbf b-\boldsymbol\gamma}{2}\Bigr).
\]
The values $C$ of \eqref{eq:layercount} take $\lambda(\br,\bc)$
multiplications and $\lambda(\br,\bc)$ additions, with $\lambda$ as in
Definition~\ref{def:layerdp}.  Given them, $\Sigma(\br,\bc,\mathcal O)$
takes $mn2^{mn}$ additions for \eqref{eq:n01O} and at most
$(\lfloor n/2\rfloor+1)^{m}(\lfloor m/2\rfloor+1)^{n-1}$ multiplications and
additions.
\end{corollary}

\begin{proof}
In the bijection of Theorem~\ref{thm:layercount}, $T_{ij}$ is even
exactly when $\varepsilon_{ij}=0$.  So $T$ has even entries on
$\mathcal O$ exactly when its layer vanishes on $\mathcal O$, and the
residual $Y$ is unconstrained.  Grouping these layers by their margins
gives the sum.
\end{proof}

\begin{example}\label{ex:2x2}
For $\br=\bc=(3,2)$, $\rho_1=\gamma_1=1$, $\rho_2,\gamma_2\in\{0,2\}$, and
equal sums leave two classes:
\[
\begin{array}{ccccc}
(\boldsymbol\rho,\boldsymbol\gamma) & \varepsilon & N_{01} & \text{residual} & C(\text{residual})\\ \hline
((1,0),(1,0)) & \bigl(\begin{smallmatrix}1&0\\0&0\end{smallmatrix}\bigr) & 1 & ((1,1),(1,1)) & 2\\
((1,2),(1,2)) & \bigl(\begin{smallmatrix}0&1\\1&1\end{smallmatrix}\bigr) & 1 & ((1,0),(1,0)) & 1
\end{array}
\]
so $|\T((3,2),(3,2))|=1\cdot2+1\cdot1=3$, the tables
$\bigl(\begin{smallmatrix}x&3-x\\3-x&x-1\end{smallmatrix}\bigr)$, $x=1,2,3$.
With $\mathcal O=\{(1,1)\}$ only the second class has
$\varepsilon_{11}=0$, and $\Sigma((3,2),(3,2),\mathcal O)=1$.
\end{example}

\section{Bit by bit}\label{sec:sampler}

Let $\mathbf a\in\N^{m}$, $\mathbf b\in\N^{n}$ denote the current row
sums and column sums.  For a set of decided cells and a parity pattern
$\sigma$ on them, let
\[
N_\sigma=\#\bigl\{T\in\T(\mathbf a,\mathbf b):\
T_{ij}\equiv\sigma_{ij}\ (\mathrm{mod}\ 2)\ \text{for each decided cell }(i,j)\bigr\}.
\]
We decide the cells in column-major order, $j=1,\dots,n$ and
$i=1,\dots,m$ within column $j$.  The conditional probability that the
next cell $(i,j)$ is odd is
\begin{equation}\label{eq:pstar}
p^*_\sigma=\frac{N_{\sigma\cup\{(i,j)\mapsto1\}}}{N_\sigma}.
\end{equation}

\subsection*{The tables of a layer}
The bit of cell $(i,j)$ is the entry of the layer $\varepsilon=T\bmod2$.
By the bijection of Theorem~\ref{thm:layercount}, a table is a layer
and a residual table, and the residual tables are counted by the
values $C$ of \eqref{eq:layercount}.  The counts of
\eqref{eq:pstar} therefore need only the $0/1$ fillings of the
undecided cells of the layer.  Three programs count them.  Let
$v\in\N^{m}$ denote the row sums of the layer left to the undecided
cells, $s$ the ones left to the undecided cells of column $j$, and
$\bar\gamma=(\gamma_{j+1},\dots,\gamma_n)$ the column sums of the layer
on the later columns.

\emph{Backward.}  For $1\le j\le n+1$, let
$N^{(j)}_{01}(v;\gamma_j,\dots,\gamma_n)$ be the number of $0/1$
fillings of the columns $j,\dots,n$ with row sums $v$ and column sums
$\gamma_j,\dots,\gamma_n$:
\[
N^{(n+1)}_{01}(v)=\mathbf 1\{v=\mathbf 0\},\qquad
N^{(j)}_{01}(v;\gamma_j,\dots,\gamma_n)=\sum_{\substack{S\subseteq[m],\ |S|=\gamma_j\\ \mathbf 1_S\le v}}
N^{(j+1)}_{01}(v-\mathbf 1_S;\gamma_{j+1},\dots,\gamma_n).
\]
In particular $N_{01}(\boldsymbol\rho,\boldsymbol\gamma)=N^{(1)}_{01}(\boldsymbol\rho;\boldsymbol\gamma)$.

\emph{Mid-column.}  For $1\le i\le m+1$ and $0\le s\le m$, let
$G_j(i,v,s;\bar\gamma)$ be the number of $0/1$ fillings of the cells
$(i,j),\dots,(m,j)$ with $s$ ones and of the columns $j+1,\dots,n$ with
column sums $\bar\gamma$, with row sums $v$; for $b\in\{0,1\}$ let
$H^b_j(i,v,s;\bar\gamma)$ count those with entry $b$ at $(i,j)$:
\begin{equation}\label{eq:n01sigma}
\begin{gathered}
G_j(m{+}1,v,s;\bar\gamma)=\mathbf 1\{s=0\}\,N^{(j+1)}_{01}(v;\bar\gamma),\\
H^b_j(i,v,s;\bar\gamma)=\mathbf 1\{v_i\ge b,\ s\ge b\}\,G_j(i{+}1,\,v-be_i,\,s-b;\bar\gamma),\\
G_j(i,v,s;\bar\gamma)=H^0_j(i,v,s;\bar\gamma)+H^1_j(i,v,s;\bar\gamma)\qquad(1\le i\le m).
\end{gathered}
\end{equation}

\emph{Forward.}  The decided bits of a layer are fixed.  Let $u\in\N^{m}$
and $w\in\N^{n}$ be the row and column counts of their ones.  A layer
with margins $(\boldsymbol\rho,\boldsymbol\gamma)$ agreeing with them
exists only if
\[
\boldsymbol\rho\ge u,\qquad \gamma_l=w_l\ (l<j),\qquad \gamma_j\ge w_j,
\]
and it leaves $v=\boldsymbol\rho-u$ and $s=\gamma_j-w_j$ to the
undecided cells.  After the bit $b$ of cell $(i,j)$ is decided,
$u\leftarrow u+be_i$ and $w\leftarrow w+be_j$.

The tables $N^{(j)}_{01}$, $G_j$ and $H^b_j$ depend only on $m$ and
$n$.  Their arguments have $v\le(n-j+1)\mathbf 1$, $s\le m$ and
$\bar\gamma\le m\mathbf 1$, and they are tabulated from the $0/1$
fillings of the cells from $(i,j)$ on, at most $2\cdot2^{mn}$ in all,
in $O(mn2^{mn})$ operations.

\begin{lemma}[Conditional counts]\label{lem:inv}
While cell $(i,j)$ is being decided, for $b\in\{0,1\}$,
\begin{equation}\label{eq:nsigma}
N_{\sigma\cup\{(i,j)\mapsto b\}}
=\sum_{\substack{(\boldsymbol\rho,\boldsymbol\gamma)\in\mathcal L(\mathbf a,\mathbf b):\ \boldsymbol\rho\ge u,\\
\gamma_l=w_l\ (l<j),\ \gamma_j\ge w_j}}
C\Bigl(\frac{\mathbf a-\boldsymbol\rho}{2},\frac{\mathbf b-\boldsymbol\gamma}{2}\Bigr)\,
H^{b}_j\bigl(i,\boldsymbol\rho-u,\gamma_j-w_j;\gamma_{j+1},\dots,\gamma_n\bigr),
\end{equation}
and $N_\sigma$ is the same sum with $G_j$ in place of $H^b_j$.  Each
sum has at most $(\lfloor n/2\rfloor+1)^{m}(\lfloor m/2\rfloor+1)^{n-1}$
terms.
\end{lemma}

\begin{proof}
By the bijection of Theorem~\ref{thm:layercount}, a table counted on
the left is a layer $\varepsilon$ agreeing with $\sigma$, with
$\varepsilon_{ij}=b$, and a residual table, of which there are
$C\bigl((\mathbf a-\boldsymbol\rho(\varepsilon))/2,(\mathbf b-\boldsymbol\gamma(\varepsilon))/2\bigr)$.
Group the layers by their margins $(\boldsymbol\rho,\boldsymbol\gamma)\in\mathcal L(\mathbf a,\mathbf b)$.
A layer of a class consists of the decided bits and a filling of the
undecided cells with row sums $\boldsymbol\rho-u$, $\gamma_j-w_j$ ones
in column $j$, column sums $\gamma_{j+1},\dots,\gamma_n$, and entry $b$
at $(i,j)$; these number
$H^b_j(i,\boldsymbol\rho-u,\gamma_j-w_j;\gamma_{j+1},\dots,\gamma_n)$.
Summing over $b$ gives $G_j$.  The number of terms is
Theorem~\ref{thm:layercount}.
\end{proof}

Let $U$ be uniform on $[0,1)$.  To sample
$\mathrm{Bernoulli}(p^*_\sigma)$ we compute a floating-point value
$\hat p$ with $|\hat p-p^*_\sigma|\le\epsilon$ by directed rounding,
generate the bits of $U$ one at a time until $U<\hat p-\epsilon$ or
$U\ge\hat p+\epsilon$, and in the remaining case compare $U$ with
$p^*_\sigma$ in exact integer arithmetic.

\begin{namedalgorithm}{EB}{The exact bit-by-bit sampler}\label{alg:exact}
Input: $(\br,\bc)$.  Output: $T\in\T(\br,\bc)$, uniformly distributed.
\begin{algorithmic}[1]
\State $N^{(j)}_{01}(v;\gamma_j,\dots,\gamma_n)$ for $j=n+1,\dots,1$ \Comment{backward}
\State $G_j(i,v,s;\bar\gamma)$ and $H^b_j(i,v,s;\bar\gamma)$ for all $j$, $i=m+1,\dots,1$, $b=0,1$ \Comment{mid-column}
\State $C(\mathbf a,\mathbf b)$ for the arguments of \eqref{eq:layercount} from $(\br,\bc)$ \Comment{residuals}
\State $T\leftarrow\mathbf 0$;\ $(\mathbf a,\mathbf b)\leftarrow(\br,\bc)$;\ $\ell\leftarrow0$
\While{$(\mathbf a,\mathbf b)\ne(\mathbf 0,\mathbf 0)$}
  \State $u\leftarrow\mathbf 0\in\N^{m}$;\ $w\leftarrow\mathbf 0\in\N^{n}$ \Comment{forward}
  \State $N\leftarrow C(\mathbf a,\mathbf b)$
  \For{$j=1,\dots,n$}
    \For{$i=1,\dots,m$}
      \State $N_1\leftarrow\displaystyle\sum_{\substack{(\boldsymbol\rho,\boldsymbol\gamma)\in\mathcal L(\mathbf a,\mathbf b):\ \boldsymbol\rho\ge u,\\
        \gamma_l=w_l\ (l<j),\ \gamma_j\ge w_j}}
        C\Bigl(\frac{\mathbf a-\boldsymbol\rho}{2},\frac{\mathbf b-\boldsymbol\gamma}{2}\Bigr)\,
        H^{1}_j\bigl(i,\boldsymbol\rho-u,\gamma_j-w_j;\gamma_{j+1},\dots,\gamma_n\bigr)$
      \State draw $U$ uniform on $[0,1)$
      \If{$U<N_1/N$}
        \State $\varepsilon_{ij}\leftarrow1$;\ $N\leftarrow N_1$
        \State $u_i\leftarrow u_i+1$;\ $w_j\leftarrow w_j+1$
      \Else
        \State $\varepsilon_{ij}\leftarrow0$;\ $N\leftarrow N-N_1$
      \EndIf
    \EndFor
  \EndFor
  \State $T\leftarrow T+2^{\ell}\varepsilon$
  \State $(\mathbf a,\mathbf b)\leftarrow\bigl((\mathbf a-u)/2,\,(\mathbf b-w)/2\bigr)$;\ $\ell\leftarrow\ell+1$
\EndWhile
\State \Return $T$
\end{algorithmic}
\end{namedalgorithm}

Lines 1--3 are computed once.  Lines 6--7 start the forward counts and
the current $N_\sigma$ of a level, line 10 is \eqref{eq:nsigma} for
$b=1$, and lines 13--16 update them; $N-N_1$ in line 16 is
\eqref{eq:nsigma} for $b=0$.  At line 18, $u$ and $w$ are the row and
column sums of $\varepsilon$.

\begin{theorem}[EB is uniform]\label{thm:exact}
Algorithm~\ref{alg:exact} returns a uniformly random element of
$\T(\br,\bc)$.
\end{theorem}

\begin{proof}
Induct on the level.  Within a level, let $\sigma$ be the pattern of
the bits decided so far.  By Lemma~\ref{lem:inv}, $N_1$ in line 10 is
$N_{\sigma\cup\{(i,j)\mapsto1\}}$, and after lines 13--16
$N=N_\sigma$, since
$N_{\sigma\cup\{(i,j)\mapsto0\}}=N_\sigma-N_{\sigma\cup\{(i,j)\mapsto1\}}$.
So the bits are drawn with the exact conditionals \eqref{eq:pstar},
and the layer $\varepsilon$ has probability
$\prod_{(i,j)}p^*_{\sigma}$ over the decided prefixes, which telescopes
to $N_\varepsilon/N_\varnothing$, the proportion of tables of
$\T(\mathbf a,\mathbf b)$ whose parity pattern is $\varepsilon$.  Those
tables are in bijection, through $T=\varepsilon+2Y$, with the tables $Y$
of the residual system
$\bigl((\mathbf a-\boldsymbol\rho(\varepsilon))/2,(\mathbf b-\boldsymbol\gamma(\varepsilon))/2\bigr)$,
so $N_\varepsilon=|\T(\text{residual})|$, and by induction $Y$ is
uniform there.  Hence
$\PP(T)=\PP(\varepsilon)\PP(Y\mid\varepsilon)=
\bigl(N_\varepsilon/|\T(\mathbf a,\mathbf b)|\bigr)\bigl(1/N_\varepsilon\bigr)=1/|\T(\mathbf a,\mathbf b)|$
for every $T$; the base case, zero margins, returns the zero table.
\end{proof}

\begin{proposition}[Bits of EB]\label{prop:bits}
Suppose every bit of Algorithm~\ref{alg:exact}, over all cells and all
levels, is decided from a single uniform $U$ as follows: the current
interval $[L,R)$ is split at $L+p^*_\sigma(R-L)$, the bits of $U$ are
generated until the subinterval containing $U$ is known, and that
subinterval becomes the current interval.  Then the expected number of
bits of $U$ generated per table is at most $\log_2|\T(\br,\bc)|+3$.
Every exact sampling algorithm uses at least $\log_2|\T(\br,\bc)|$
random bits in expectation.  If each bit is instead decided as above
from its own uniform, the expected number of random bits is at most
$2mn(1+\lfloor\log_2M\rfloor)$.
\end{proposition}

\begin{proof}
The bits of one level, then of the next, are a sequence of binary
decisions with exact conditional probabilities whose product over a
table is $1/|\T(\br,\bc)|$ (Theorem~\ref{thm:exact}), so the table is a
source with $|\T(\br,\bc)|$ equiprobable outcomes and entropy
$\log_2|\T(\br,\bc)|$.  The interval algorithm of Han and Hoshi
\cite{HH97} generates such a source from a fair coin, refining the
interval one decision at a time exactly as stated, and its expected
number of coin flips is at most the entropy plus three.  The lower
bound is Knuth and Yao's \cite{KY76}: any procedure producing a random
variable from fair bits uses at least its entropy in expectation.  For
the per-cell count, each bit is $\mathbf 1\{U<p^*_\sigma\}$ for $U$
uniform, decided from the fair bits of $U$ in order until the first
one differs from the corresponding bit of the binary expansion of
$p^*_\sigma$; the number of bits consumed is at most the index of that
first disagreement, whose expectation is $\sum_{k\ge1}2^{-(k-1)}=2$.
\end{proof}

\begin{proposition}[Cost of EB]\label{prop:costebfixed}
Lines 1--2 of Algorithm~\ref{alg:exact} take $O(mn2^{mn})$ operations
and line 3 takes $\lambda(\br,\bc)$ multiplications and as many
additions.  Each table then takes at most
\[
mn(1+\lfloor\log_2M\rfloor)\Bigl(\Bigl\lfloor\frac n2\Bigr\rfloor+1\Bigr)^{m}\Bigl(\Bigl\lfloor\frac m2\Bigr\rfloor+1\Bigr)^{n-1}
\]
multiplications and as many additions of integers of at most
$mn\log_2(2M+2)$ bits, and $O(mn\log M)$ further operations.
\end{proposition}

\begin{proof}
Lines 1--2 are the tabulation above, and line 3 is
Proposition~\ref{prop:layercost}.  A level makes $mn$ decisions, each
evaluating one sum in line 10 and one subtraction in line 16.  The sum
has at most $(\lfloor n/2\rfloor+1)^{m}(\lfloor m/2\rfloor+1)^{n-1}$
terms by Lemma~\ref{lem:inv}, each the product of a value of $H^1_j$
and a value $C$ at a residual of $(\mathbf a,\mathbf b)$.  Every such
value is stored: the margins at the next level are the residual of
the current margins under a layer with $N_{01}>0$, line 3 follows
every such class from $(\br,\bc)$, and by Lemma~\ref{lem:box} the
residual lies in $\mathcal A_{\ell+1}$.  A table passes through at most
$1+\lfloor\log_2M\rfloor$ levels, and
$|\T(\mathbf a,\mathbf b)|\le(M+1)^{mn}$ bounds the bit lengths.
\end{proof}

\begin{remark}\label{rem:float}
Each count may be stored as an interval with directed rounding; the
width of the interval is absorbed into the certified intervals of
\S\ref{sec:leadbits}.
\end{remark}

\begin{proof}[Proof of Theorem~\ref{thm:main}]
For $M\ge2$ and $m,n\ge2$, $1+\lfloor\log_2M\rfloor\le2\log_2M$,
$n(\lfloor n/2\rfloor+1)\le\binom{n+2}{2}$,
$m(\lfloor m/2\rfloor+1)\le\binom{m+2}{2}$ and
$\lfloor n/2\rfloor+1\le n/2+1$.  The term $mn2^{mn}$ is the cost of
$N_{01}$ and of the tables of \eqref{eq:n01sigma}, which depend only
on $m$ and $n$ and are computed once, without a factor $\log M$.  The
term $\tbinom{n+2}{2}^{m}\tbinom{m+2}{2}^{n-1}\log M$ is the cost of the
problem $(\br,\bc)$ and of all its subproblems, the arguments of
\eqref{eq:layercount}, each solved once: at most $n^{m}m^{n-1}$ of them
at each of the $1+\lfloor\log_2M\rfloor$ depths, with at most
$(\lfloor n/2\rfloor+1)^{m}(\lfloor m/2\rfloor+1)^{n-1}$ terms each
(Theorem~\ref{thm:layercount}, Proposition~\ref{prop:layercost}).  (i)
is Corollary~\ref{cor:parity} with this bound.
(ii) Algorithm~\ref{alg:exact} is Algorithm~1 of \cite{DZ20} with the
counts \eqref{eq:pstar} made explicit; (ii) is Theorem~\ref{thm:exact}
with Propositions~\ref{prop:layercost} and~\ref{prop:costebfixed}, and
the bit count is Proposition~\ref{prop:bits} for the version in which
all bits are decided from one uniform by interval refinement; with a
fresh uniform for every cell, as in the listing, the same proposition
gives $2mn(1+\lfloor\log_2M\rfloor)$.
\end{proof}

\begin{remark*}[The border cells of \cite{DZ20}]
Algorithm~1 of \cite{DZ20} decides the cells $(i,j)$ with $i<m$ and
$j<n$ and sets the last row and the last column by parity.
Algorithm~\ref{alg:exact} decides every cell by \eqref{eq:pstar}.  At
a cell fixed by parity \eqref{eq:pstar} is $0$ or $1$, so both draw the
same layer.  The ratio \eqref{eq:pstar} is to be used in place of the
probabilities $f(i,j,k,\br,\bc)$ of \cite{DZ20}, without the factors
$y_j$ that multiply the counts there at the cells with $i=m-1$ or
$j=n-1$ (\texttt{rem\_dz20\_border\_cells.py}).
\end{remark*}

\begin{remark}[Programs on the entries]\label{rem:integer}
The counts \eqref{eq:pstar} may instead be computed from the entries
of the table, without the values $C$.  Let $v\le\mathbf a$ be the row
sums left to the undecided cells and $s\le b_j$ the total left to
column $j$.  The backward values $B_j(v)=|\T(v;b_j,\dots,b_n)|$ come
from the layer recursion on the columns $j,\dots,n$,
\[
\begin{gathered}
B_{n+1}(v)=\mathbf 1\{v=\mathbf 0\},\qquad B_j(v)=C_j(v;b_j,\dots,b_n),\\
C_j(x;y)=\sum_{(\boldsymbol\rho,\boldsymbol\gamma)\in\mathcal L_j(x;y)}
N^{(j)}_{01}(\boldsymbol\rho;\boldsymbol\gamma)\,
C_j\Bigl(\frac{x-\boldsymbol\rho}{2};\frac{y-\boldsymbol\gamma}{2}\Bigr),
\end{gathered}
\]
$C_j(\mathbf 0;\mathbf 0)=1$, with $\mathcal L_j(x;y)$ the set
$\mathcal L$ of Definition~\ref{def:layerdp} for $m\times(n-j+1)$
tables.  The mid-column and forward programs run over the entries
$t$:
\[
\begin{gathered}
G'_j(m{+}1,v,s)=\mathbf 1\{s=0\}\,B_{j+1}(v),\qquad
G'_j(i,v,s)=\sum_{t=0}^{v_i\wedge s}G'_j(i{+}1,\,v-te_i,\,s-t),\\
H'^{b}_j(i,v,s)=\sum_{\substack{0\le t\le v_i\wedge s\\ t\equiv b\ (\mathrm{mod}\ 2)}}G'_j(i{+}1,\,v-te_i,\,s-t),\\
F(v,s)\leftarrow\sum_{\substack{t\ge0\\ t\equiv b\ (\mathrm{mod}\ 2)}}F(v+te_i,\,s+t)\quad\text{after the bit $b$ of $(i,j)$},
\end{gathered}
\]
with $F=\mathbf 1\{(v,s)=(\mathbf a,b_1)\}$ at the start of a level and
$F(v,b_{j+1})\leftarrow F(v,0)$, $F(v,s)\leftarrow0$ for $s\ne b_{j+1}$
after column $j$.  Then
$N_{\sigma\cup\{(i,j)\mapsto b\}}=\sum_{(v,s)}F(v,s)\,H'^{b}_j(i,v,s)$,
since a table is a filling of the decided cells and a filling of the
undecided cells with the same $(v,s)$.  With
$K_j=(\lfloor(n-j+1)/2\rfloor+1)^{m}(\lfloor m/2\rfloor+1)^{n-j}$, a
level with margins $(\mathbf a,\mathbf b)$ costs at most
\[
2(1+\lfloor\log_2M\rfloor)\prod_i(a_i+1)\sum_{j=1}^{n}m^{n-j}K_j
\;+\;7m\prod_i(a_i+1)\sum_{j=1}^{n}(b_j+2)^{2}
\]
operations: the backward values at the $\prod_i(a_i+1)$ starting points
$v$, whose arguments at each depth have at most $\prod_i(a_i+1)$ row
parts and $m^{n-j}$ column parts; and the mid-column, parity and
forward tables, with at most $(m+1)\prod_i(a_i+1)(b_j+1)$ entries of at
most $b_j+1$ terms, and the inner products.  This is polynomial in $M$
of degree $m+2$ per level, against $O(\log M)$ for
Algorithm~\ref{alg:exact} with the tables of a layer.
\end{remark}

\begin{remark}[The column sweep]\label{rem:sweep}
In Remark~\ref{rem:integer} the backward values may instead come from
the column sweep of Nijenhuis and Wilf \cite{NW78},
\[
B_{n+1}(v)=\mathbf 1\{v=\mathbf 0\},\qquad
B_j(v)=\sum_{\substack{t\in\N^{m},\ |t|=b_j\\ t\le v}}B_{j+1}(v-t).
\]
At margins $(\mathbf a,\mathbf b)$ this has at most $\prod_i(a_i+1)$
arguments per column and $\binom{b_j+m-1}{m-1}$ terms each.  For
$m\ge3$, $(b_j+1)^{2}\le2\binom{b_j+2}{2}\le2\binom{b_j+m-1}{m-1}$, so a
level costs at most $(4m+1)\,n\binom{b_{\max}+m-1}{m-1}\prod_i(a_i+1)$
operations.  At level $\ell$ the margins are at most
$\lfloor\br/2^{\ell}\rfloor$ and $\lfloor\bc/2^{\ell}\rfloor$.  With
$\bar\tau(\br,\bc)=n\binom{c_{\max}+m-1}{m-1}\prod_i(r_i+1)$, $S$ tables then
cost at most
\[
(4m+1)\,S\sum_{\ell=0}^{\lfloor\log_2M\rfloor}\bar\tau\Bigl(\Bigl\lfloor\frac{\br}{2^{\ell}}\Bigr\rfloor,\Bigl\lfloor\frac{\bc}{2^{\ell}}\Bigr\rfloor\Bigr)
\le(4m+1)\,S\,(1+\lfloor\log_2M\rfloor)\,n\binom{c_{\max}+m-1}{m-1}\prod_i(r_i+1)
\]
operations, a polynomial in $M$ of degree $2m-1$, against
$O\bigl(mn2^{mn}+(\tbinom{n+2}{2}^{m}\tbinom{m+2}{2}^{n-1}+S\,mn(n/2+1)^{m}(m/2+1)^{n-1})\log M\bigr)$
for Algorithm~\ref{alg:exact} (Theorem~\ref{thm:main}).
\end{remark}

\subsection{Leading bits}\label{sec:leadbits}
Remark~2.1 of \cite{DZ20} observes that a decision needs on average
the leading two bits of its probability.  Every term of
\eqref{eq:layercount} is nonnegative, so rounding does not amplify.
Let $r\ge1$ be the number of certified leading bits, and let
\[
t=2(1+\lfloor\log_2M\rfloor)\Bigl(\Bigl\lfloor\frac n2\Bigr\rfloor+1\Bigr)^{m}\Bigl(\Bigl\lfloor\frac m2\Bigr\rfloor+1\Bigr)^{n-1},\qquad
p=r+\lceil\log_2t\rceil+3 .
\]

\begin{theorem}[Leading bits]\label{thm:leadbits}
Evaluate \eqref{eq:layercount} keeping the $p$ leading bits of every
product and every partial sum, rounded down, and again rounded up.
Let $K=(\lfloor n/2\rfloor+1)^{m}(\lfloor m/2\rfloor+1)^{n-1}$.
\begin{enumerate}
\item[(i)] $C^{-}(\mathbf a,\mathbf b)\le|\T(\mathbf a,\mathbf b)|\le C^{+}(\mathbf a,\mathbf b)\le(1+2^{-r})\,C^{-}(\mathbf a,\mathbf b)$
at every argument.
\item[(ii)] Let $N^{\pm}_1$ and $N^{\pm}_\sigma$ be the sums of
Lemma~\ref{lem:inv} with $H^1_j$ and with $G_j$, computed from $C^{\pm}$.  Deciding each bit of
Algorithm~\ref{alg:exact} by comparing $U$ with $N^{-}_1/N^{+}_\sigma$
and $N^{+}_1/N^{-}_\sigma$, and with $N_1/N_\sigma$ only when $U$ lies
between them, is exact, and uses $N_1/N_\sigma$ with probability at
most $2^{2-r}$.
\item[(iii)] An operation on the $p$-bit mantissas costs $O(mnp)$ bit
operations, against $O(m^{2}n^{2}\log M)$ on exact values.
\item[(iv)] With $r=\lceil\log_2(S\,m^{2}n^{2}(1+\lfloor\log_2M\rfloor)^{2})\rceil+2$,
the tables and $S$ samples take in expectation
\[
O\bigl(mnp\,(1+\lfloor\log_2M\rfloor)\,K\,(n^{m}m^{n-1}+S\,mn)\bigr)
\]
bit operations, $p=O(\log S+\log\log M+m\log n+n\log m)$; exact values
take the same with $mnp$ replaced by $m^{2}n^{2}\log M$.
\end{enumerate}
\end{theorem}

\begin{proof}
(i) Rounding a nonnegative number down or up to $p$ bits multiplies it
by a factor in $[1-x,1+x]$, $x=2^{1-p}$.  A term of
\eqref{eq:layercount} meets at most $K+1$ roundings per depth, so at
most $t$ in all, and induction on the depth gives
$(1-x)^{t}|\T|\le C^{-}\le|\T|\le C^{+}\le(1+x)^{t}|\T|$.  Since
$x\le1/16$ and $tx\le2^{-r-2}$,
$C^{+}/C^{-}\le((1+x)/(1-x))^{t}\le e^{3tx}\le1+2^{-r}$, using
$e^{y}\le1+1.22\,y$ on $[0,3/8]$.
(ii) $N_1$ and $N_\sigma$ are sums of products of $C$ with the nonnegative $H^1_j$ and $G_j$, so
$N^{-}\le N\le N^{+}\le(1+2^{-r})N^{-}$ for both, and $N_1/N_\sigma$ lies
in $[N^{-}_1/N^{+}_\sigma,\,N^{+}_1/N^{-}_\sigma]$, of length at most
$(1+2^{-r})^{2}-1\le2^{2-r}$.  Outside this interval the comparison
agrees with the exact one, and inside it the exact ratio decides.
(iii) A multiplication has a factor of at most $mn$ bits.
(iv) The rounded tables take $4\lambda(\br,\bc)$ operations and a
sample twice the bound of Proposition~\ref{prop:costebfixed}, on
$p$-bit mantissas.  Let $q=2^{2-r}$.  The exact values are computed on
first use and kept, at most $2\lambda(\br,\bc)$ operations, needed with
probability at most $S\,mn(1+\lfloor\log_2M\rfloor)q$ by (ii) and the
union bound, and each use costs $2K$ more.  The choice of $r$ gives
$S\,mn(1+\lfloor\log_2M\rfloor)q\le1/(mn(1+\lfloor\log_2M\rfloor))$, so
the exact work costs $O(mn(\lambda(\br,\bc)+K))$ bit operations.
Proposition~\ref{prop:layercost} gives
$\lambda(\br,\bc)\le(1+\lfloor\log_2M\rfloor)n^{m}m^{n-1}K$, and
$\log_2t=O(\log\log M+m\log n+n\log m)$.
\end{proof}

\begin{remark}[Impact]\label{rem:leadbits}
The stored values shrink from $mn\log_2(2M+2)$ bits to
$p=r+\lceil\log_2t\rceil+3$ bits, and the bit cost of an operation from
$O(m^{2}n^{2}\log M)$ to $O(mnp)$, for the same exact output: in $M$,
the cost of Theorem~\ref{thm:main} falls from $\log^{2}M$ to
$\log M\log\log M$.  With $r\le30$ the mantissas fit an IEEE double
with directed rounding: $p=47$ at $(5,4,3)/(4,3,3,2)\cdot10^{6}$, where
the bound $mn\log_2(2M+2)$ on the stored values is $279$ bits and the
count itself has $124$, and $p=39$ with $r=20$ at Snee's data of
Section~\ref{sec:computations}, where the bound is $147$ bits and the
count has $51$.  Exact
arithmetic is then needed only in the fallback of (ii), with
probability at most $2^{2-r}$ per decision.  In CPython the rounding
costs more time than the shorter integers save: the two rounded tables
at $(5,4,3)/(4,3,3,2)\cdot10^{6}$ take $1.6$ seconds against $0.8$ for
the exact one (\texttt{thm15\_leading\_bits.py}).
\end{remark}

\section{Two rows}\label{sec:tworows}

For $m=2$ a table is its first row $x=(T_{11},\dots,T_{1n})$, with
$0\le x_j\le c_j$ and $\sum_jx_j=r_1$.  For $h\in\N^{n}$ let
\[
W(N;h)=\sum_{S\subseteq[n]}(-1)^{|S|}\binom{N-\sum_{j\in S}(h_j+1)+n-1}{n-1},
\qquad\binom{a}{n-1}=0\ \text{for}\ a<n-1,
\]
the number of $x\in\N^{n}$ with $x\le h$ and $\sum_jx_j=N$.

\begin{theorem}[Two rows]\label{thm:tworows}
Let $m=2$.
\begin{enumerate}
\item[(i)] $|\T(\br,\bc)|=W(r_1;\bc)$ and
\[
\Sigma(\br,\bc,\mathcal O)=\sum_{\varepsilon}W\Bigl(\frac{r_1-\sum_j\varepsilon_j}{2};\Bigl(\Bigl\lfloor\frac{c_j-\varepsilon_j}{2}\Bigr\rfloor\Bigr)_j\Bigr)
\]
over the $\varepsilon\in\{0,1\}^{n}$ with $\varepsilon_j=0$ if
$(1,j)\in\mathcal O$, $\varepsilon_j\equiv c_j$ if $(2,j)\in\mathcal O$,
and $\sum_j\varepsilon_j\equiv r_1\pmod2$.  They cost $O(n2^{n})$ and
$O(n4^{n})$ arithmetic operations on integers of $O(n\log(nM))$ bits.
\item[(ii)] Algorithm~3 of \cite{DZ20} draws $x_1,\dots,x_{n-1}$
independently and uniformly from $\{0,\dots,c_j\}$ and accepts when
$r_1-\sum_{j<n}x_j\in[0,c_n]$.  A pass is accepted with probability
\[
p_n=\frac{|\T(\br,\bc)|}{\prod_{j<n}(c_j+1)},
\]
and $\dtv\bigl((T_{11},\dots,T_{1,n-1}),(U_1,\dots,U_{n-1})\bigr)=1-p_n$,
$U_j$ independent and uniform on $\{0,\dots,c_j\}$, $T$ uniform on
$\T(\br,\bc)$.
\end{enumerate}
\end{theorem}

\begin{proof}
(i) Inclusion--exclusion over the bounds $x_j\le h_j$, with
$|\{x\ge0:\sum_jx_j=N\}|=\binom{N+n-1}{n-1}$.  A table has
$T_{1j}\equiv\varepsilon_j$ and $T_{2j}\equiv c_j-\varepsilon_j$, the
conditions of $\mathcal O$ fix $\varepsilon_j$ on the columns they meet,
and $T_{1j}=\varepsilon_j+2y_j$ gives
$0\le y_j\le\lfloor(c_j-\varepsilon_j)/2\rfloor$ and
$\sum_jy_j=(r_1-\sum_j\varepsilon_j)/2$.  Each binomial costs $O(n)$
operations.  (ii) Each table is accepted from exactly one draw.  Every
first row has probability $\prod_j(c_j+1)^{-1}$ under $U$, so the first
$n-1$ entries of a uniform table have the law of $(U_1,\dots,U_{n-1})$
restricted to the event $\{r_1-c_n\le\sum_{j<n}U_j\le r_1\}$, of
probability $p_n$, and the distance between a law and its restriction
to an event of probability $p$ is $1-p$.
\end{proof}

\section{Computations}\label{sec:computations}

The scripts of \texttt{verify/} run in exact integer arithmetic on one
core of an x86-64 server in CPython~3.12, each on its own, with the
standard library only.

\subsection*{Large margins}
For $\br=(5,4,3)\cdot10^{6}$ and $\bc=(4,3,3,2)\cdot10^{6}$ the
recursion has $23$ depths, reaches $6{,}491$ distinct arguments, and sums
$362{,}036$ terms, at most the $\lambda(\br,\bc)=1.37\cdot10^{6}$ of
Proposition~\ref{prop:layercost}, which counts the full boxes
$\mathcal A_\ell$:
\[
|\T(\br,\bc)|=19794514777880138968222257566675500001,
\]
in $0.8$ seconds (\texttt{sec5\_computations.py}).
Algorithm~\ref{alg:exact} then returns a table in $32$
milliseconds.  The column sweep of Nijenhuis and Wilf \cite{NW78}
tabulates the completions of a table column by column as a function
of the row sums still to be spent.  It costs at most
$n\binom{c_{\max}+m-1}{m-1}\prod_i(r_i+1)\le n(M+m)^{2m-1}/(m-1)!$
operations on up to $(M+1)^{m}$ stored integers, $1.9\cdot10^{33}$ here.
The bound of Proposition~\ref{prop:layercost} is below the sweep's
$n\binom{M+m-1}{m-1}(M+1)^{m}$, the binomial form with every margin
equal to $M$, for $M\ge14$ at $3\times4$ and for $M\ge24$ at
$4\times5$.  With
$t=9{,}936$ and $r=10,20,30$ in Theorem~\ref{thm:leadbits}, the largest
$C^{+}/C^{-}-1$ over the $6{,}491$ arguments is $2.3\cdot10^{-6}$,
$2.0\cdot10^{-9}$ and $1.8\cdot10^{-12}$
(\texttt{thm15\_leading\_bits.py}).

\begin{remark}[Sharp counts]\label{rem:sharp}
With $P_k(z)=1+z+\dots+z^{k-1}$, a box has at most as many arguments as
the largest coefficient of $P_n(z)^{m}P_m(z^{-1})^{n}$, and an argument
has at most as many terms as the largest number of pairs
$(\boldsymbol\rho,\boldsymbol\gamma)$ with prescribed parities and
$\sum_i\rho_i=\sum_j\gamma_j$:
\[
\begin{array}{lccc}
 & 3\times3 & 3\times4 & 4\times4\\ \hline
\text{arguments, sharp} & 141 & 780 & 8{,}092\\
\text{arguments, Theorem~\ref{thm:layercount}} & 243 & 1{,}728 & 16{,}384\\
\text{terms, sharp} & 20 & 96 & 1{,}107\\
\text{terms, Theorem~\ref{thm:layercount}} & 32 & 216 & 2{,}187
\end{array}
\]
The largest boxes and term counts attain the sharp values at
$(5,4,3)/(4,3,3,2)\cdot10^{6}$, at $1000\cdot(\mathbf 1,\mathbf 1)$ for
$4\times4$, and at random $3\times3$, $3\times4$ and $2\times5$ systems
with margins from $10^{5}$ to $10^{9}$ (\texttt{rem18\_sharp\_counts.py}).
\end{remark}

\subsection*{Snee's hair and eye color data}
The table of hair color by eye color of $592$ students \cite{Snee74}
is
\[
T=\begin{pmatrix}68&20&15&5\\119&84&54&29\\26&17&14&14\\7&94&10&16\end{pmatrix},
\qquad
\br=(108,286,71,127),\quad\bc=(220,215,93,64),
\]
with $\chi^{2}(T)=138.29$.  The recursion gives
\[
|\T(\br,\bc)|=1{,}225{,}914{,}276{,}768{,}514
\]
in $2$ seconds, the number reported by Diaconis and Gangolli \cite{DG95}
and by \cite{DSimper22}.
Algorithm~\ref{alg:exact} returns a table in $45$ milliseconds.  The volume statistic
$V(T)=|\{T'\in\T(\br,\bc):\chi^{2}(T')\le\chi^{2}(T)\}|/|\T(\br,\bc)|$
of Diaconis and Gangolli \cite{DG95}, after Diaconis and Efron
\cite{DE85}, is estimated from $4{,}000$ tables of
Algorithm~\ref{alg:exact} as $V=0.1480\pm0.0056$, against $0.1534$ from
the Markov chain of \cite{DH25} (\texttt{sec5\_computations.py}).

\subsection*{Two rows}
Theorem~\ref{thm:tworows}(i) agrees with \eqref{eq:layercount} at
\[
\br=(3000001,2999999),\qquad\bc=(1000003,2000000,1499998,1499999),
\]
and the parity counts and the identity $1-p_n$ agree with enumeration
on random small systems (\texttt{thm17\_two\_rows.py}).

\ifarxiv
\section*{Declaration on the use of artificial intelligence}
This research was carried out in extended interactive sessions with
the large language model Claude (Anthropic), used as a research and
writing assistant.  The AI system contributed, under the author's
direction: initial derivations and first drafts of the results and
proofs; the numerical verification programs whose outputs are reported
in \S\ref{sec:computations}; and the drafting of the manuscript.  The
author formulated the research program and the questions, directed
each stage, independently checked the mathematical statements and
proofs, and takes sole and full responsibility for the correctness,
integrity, and originality of the work.  In accordance with publisher
policy, the AI system is not listed as an author and is not cited as a
source.
\fi

\end{document}